\documentclass[journal,10pt,letterpaper]{IEEEtran}
\usepackage[letterpaper,margin=1in]{geometry}
\usepackage[T1]{fontenc}
\usepackage{amsmath,amsthm,mathtools}
\usepackage{newtxtext,newtxmath}
\usepackage{bm}
\usepackage{graphicx,booktabs,array,tabularx,microtype}
\usepackage{algorithm,algpseudocode}
\usepackage{tikz}
\usepackage{pgfplots}
\pgfplotsset{compat=1.18}
\usetikzlibrary{positioning,arrows.meta}
\usepackage[hidelinks]{hyperref}
\hypersetup{pdftitle={Certified Rate Allocation for Correlated Gaussian Multiple-Access Channels},pdfauthor={Rubin Zhang and Ning Zhang},pdfsubject={Affine resolvent bounds and convex risk design},pdfkeywords={Gaussian MAC, SIC, chance constraints, verified computation}}
\usepackage{cleveref}
\usepackage{enumitem}
\usepackage{float}
\usepackage{cite}

\setlist{itemsep=1pt,topsep=2pt}
\newtheorem{theorem}{Theorem}[section]

\newtheorem{lemma}[theorem]{Lemma}
\newtheorem{corollary}[theorem]{Corollary}
\theoremstyle{remark}\newtheorem{remark}[theorem]{Remark}
\newcommand{\E}{\mathbb E}
\newcommand{\Prob}{\mathbb P}
\newcommand{\R}{\mathbb R}

\newcommand{\tr}{\operatorname{tr}}
\newcommand{\diag}{\operatorname{diag}}

\newcommand{\op}{\mathrm{op}}
\newcommand{\CN}{\mathcal{CN}}
\newcommand{\calC}{\mathcal C}

\newcommand{\eps}{\varepsilon}

\title{Certified Rate Allocation for Correlated Gaussian Multiple-Access Channels}
\author{Rubin~Zhang and Ning~Zhang%
\thanks{R. Zhang is with the School of Mathematics and Statistics, Huazhong University of Science and Technology, Wuhan, Hubei 430074, China, and with the Department of Mathematical and Statistical Sciences, University of Alberta, Edmonton, Alberta T6G 2G1, Canada (e-mail: rbzhang3@163.com).}%
\thanks{N. Zhang is with the School of Mathematics and Statistics, Huazhong University of Science and Technology, Wuhan, Hubei 430074, China (e-mail: nzhang2@hust.edu.cn). Corresponding author: Ning Zhang.}%
\thanks{R. Zhang received support from the China Scholarship Council (CSC). N. Zhang received support from the National Natural Science Foundation of China (Grant No. 62535007) and Huazhong University of Science and Technology (Grant No. 5003011074).}%
}
\begin{document}
\maketitle
\begin{abstract}
Statistics-based uplink rates avoid a new rate decision for each fading realization, but a predicted rate need not be feasible in the next channel. We construct a rate box for a finite-dimensional correlated Gaussian multiple-access channel that lies in the instantaneous capacity region with a prescribed joint probability. The user covariances may differ, be singular, and fail to commute. Our main step is a single conditional Laplace bound. It treats the random interference resolvent and the desired-user quadratic form in one calculation. Grouped successive-interference-cancellation prefixes then certify a full rate box without enumerating user subsets. The required mean is bounded by a computable affine moment projection with explicit Gaussian moments. A restricted convex risk design improves the resulting utility. We test noncommuting block models and full-array spatial correlation, with load and outage sweeps and independent sample calibration. In the tested settings, the sample-minimum baseline gives higher rates but needs repeated channel draws. The analytical design uses known covariances alone and has a deterministic design cost for fixed system size. We report its rate--cost tradeoff and the limits of the certificate.
\end{abstract}
\begin{IEEEkeywords}
Multiple-access channels, spatial correlation, outage probability, successive interference cancellation, convex optimization.
\end{IEEEkeywords}
\section{Introduction}
\subsection{From statistical prediction to joint rate feasibility}
Channel statistics help set rates without tracking every change in the channel. But in an uplink Gaussian multiple-access channel (MAC), every user subset has a sum-rate constraint. These constraints form a downward-closed polymatroid. Successive interference cancellation (SIC) reaches its dominant-face vertices \cite{tse,bach}. A good prediction of average rates does not show that a chosen rate vector is feasible for the next channel realization.

Our goal is to build a fixed rate box from known user covariances and a joint outage budget $\eta$. The box must lie in the instantaneous MAC capacity region with probability at least $1-\eta$. We choose rates before observing the data channel. The receiver has current channel state information (CSI). The guarantee covers fading outage with ideal Gaussian codes. A safe box is a smaller target than an approximation of the full random capacity region.

The main problem is the random interference inverse in each user's SIC quadratic form. When we condition on the other users' channels, the Gaussian Laplace transform is exact. But its resolvent trace is still random. We use an affine moment bound for the mean and put a Gaussian moment-generating-function (MGF) bound directly into the same transform. So we do not need a separate outage event for the mean. We also use grouped interference supersets to reduce statistical calculations. We still count every physical user in the probability bound.

\subsection{Relationship to existing methods}
Earlier work uses deterministic equivalents to predict ergodic rate regions and design precoders for correlated MIMO-MACs \cite{couillet}. Other work covers non-Gaussian channels and broader correlation models \cite{wen}. Gaussian integration by parts and Poincar\'e inequalities are also standard tools for mutual-information analysis \cite{hachem}. They are used in recent cell-free massive-MIMO studies \cite{fu2026}. Our target is a finite-dimensional joint feasibility guarantee, rather than an ergodic-rate estimate.

Classical outage-capacity analysis considers joint and individual outages, power allocation, and successive decoding in fading MACs \cite{li2005}. Other studies optimize utility over fading-MAC polymatroids \cite{parandeh}. Other work bounds symmetric-rate outage and studies when the symmetric rate reaches the sum-capacity face \cite{domanovitz}. We instead construct rates that may differ across correlated users, using one fixed group order. The method certifies an inner rate box for a selected SIC group order.

Exponential-moment methods for chance constraints are well known \cite{nemirovski}. So are conic methods for complex-Gaussian downlink SINR constraints \cite{wang}. Here the random inverse depends on the other uplink users. Sample-based and tolerance-limit methods use independent samples to certify decisions \cite{campi,wilks}. We give both methods the same known covariance information. The calibration channels can be simulated; they need not be measured. We report the sample-minimum marginal risk $1/(N+1)$ and a separate confidence statement for the risk after calibration. The corresponding sample counts differ between marginal and conditional guarantees.

Matrix-moment projection and Gauss-type quadrature are established methods \cite{golub,liquadrature,fenu}. Our affine bound is a degree-one matrix-moment projection written with centered moments. The main role of this established moment projection is to supply the mean for the probabilistic SIC certificate. We also give its form using raw moments. The new application is to noncommuting Gaussian interference, joint SIC reliability, and a design domain that can be checked. We use established verified-computation tools \cite{rump} to check the formulas. Table~\ref{tab:literature} compares the goals of related work.

\begin{table*}[t]
\centering\small
\caption{Related methods and the joint-feasibility objective of this paper.}\label{tab:literature}
\begin{tabularx}{\textwidth}{@{}p{.22\textwidth}p{.31\textwidth}X@{}}\toprule
Reference or method & Main object & Distinction in the present work \\\midrule
Correlated-MAC DEs \cite{couillet,wen} & Large-system mutual information and ergodic-rate prediction & Finite-dimensional simultaneous box inclusion; no spectral limit or DE-bias premise in the proposed certificate \\
Fading-MAC outage regions \cite{li2005} & Common and individual outage under CSI and power adaptation & Fixed covariance-driven finite-dimensional rate boxes with noncommuting correlations and a prescribed joint probability \\
MAC resource allocation \cite{parandeh} & Concave utility and polymatroid-based rate/power policies & Offline covariance-driven rates with a prescribed joint fading-outage budget \\
Symmetric-capacity bounds \cite{domanovitz} & Distribution of a symmetric rate in a Rayleigh MAC & Heterogeneous noncommuting covariance matrices and generally unequal grouped rates \\
Chance-constrained beamforming \cite{wang} & Gaussian-uncertainty downlink SINR constraints & Conditional quadratic form with a random interference resolvent, averaged in one Laplace step \\
Scenario/tolerance methods \cite{campi,wilks} & Sample-dependent rate and calibration confidence & Same-information comparison at matched marginal risk; deterministic analytical output versus random calibrated output \\
Matrix-moment methods \cite{golub,liquadrature,fenu} & Projection/quadrature bounds for inverse functions & Degree-one projection specialized to heterogeneous Gaussian interference and joint rate certification \\\bottomrule
\end{tabularx}
\end{table*}

\subsection{Contributions and scope}
Our main contribution is a finite-dimensional joint outage guarantee for an entire rate box. The conditional Laplace bound in \cref{thm:laplace} accounts for random interference and the desired-user quadratic form in a single event. Grouped interference supersets in \cref{thm:box} make the bound usable for all users without user-subset enumeration. A computable affine resolvent mean bound, proved in \cref{thm:affine}, provides the deterministic input. A convexity test for fixed design bands, in \cref{thm:band}, gives a restricted risk-optimization method and a dual quality bound. We compare one-stage and two-stage certificates, sample-based calibration under the same covariance information, and their computation costs.\par\noindent\textit{Scope and assumptions:} Users have independent proper-complex Gaussian fading with known fixed covariance and power. The receiver has ideal instantaneous CSI. The joint outage bound concerns instantaneous Gaussian-MAC feasibility; it does not model finite-blocklength decoding errors or imperfect CSI. Exact rational model certificates and floating-point spatial experiments have separate numerical status.
\section{Channel model and certification objective}\label{sec:model}
Let $M\ge1$ and $K\ge1$. User $i$ has the independent channel column
\begin{equation}\label{eq:model}
 x_i=M^{-1/2}A_i^{1/2}g_i,\qquad g_i\sim\CN(0,I_M),\qquad A_i\succeq0.
\end{equation}
The covariance matrices are deterministic and known to the statistical rate designer. The real and imaginary parts of $g_i$ are independent $N(0,I_M/2)$. Fixed user powers and the receiver-noise variance are absorbed into $A_i$. No commutation or positive lower spectral bound is assumed. The finite-dimensional certificate theorems impose no asymptotic relation between $K$ and $M$.

Write $V_0=\{1,\ldots,K\}$ and, for $S\subseteq V_0$, define
\begin{equation}\label{eq:rank}
\begin{aligned}
 f(S)&=\log\det\left(I_M+\sum_{i\in S}x_ix_i^*\right),\\
 \calC(X)&=\{r\in\R_+^K:r(S)\le f(S)\ \forall S\subseteq V_0\}.
\end{aligned}
\end{equation}
Here $r(S)=\sum_{i\in S}r_i$. Natural logarithms give rates in nat/user/use. The receiver knows the current channel and may use ideal SIC. The coding interpretation is the usual closure of the Gaussian MAC capacity region for each fixed $(M,K)$ and channel realization; it is not a finite-blocklength coding guarantee.

For $i\notin P$, the determinant lemma gives the marginal
\begin{equation}\label{eq:marginal}
\begin{aligned}
 c_i(P)&=f(P\cup\{i\})-f(P)\\
 &=\log\!\left(1+x_i^*\left(I_M+\sum_{k\in P}x_kx_k^*\right)^{-1}x_i\right).
\end{aligned}
\end{equation}
The inverse order on positive definite matrices implies $c_i(P)\ge c_i(Q)$ when $P\subseteq Q$. So $f$ is normalized, monotone and submodular. For an \emph{addition order} $\rho$, its greedy vertex has coordinates $c_{\rho(j)}(\{\rho(1),\ldots,\rho(j-1)\})$. The actual SIC decoding order is the reverse of this addition order.

\section{An affine moment bound for the expected resolvent}\label{sec:affine}
The next theorem is independent of the Gaussian model. It uses only three moments of a random positive matrix.
\begin{theorem}[Affine-resolvent bound and test-family optimality]\label{thm:affine}
Let $T$ be a random Hermitian matrix with $T\succeq I$ almost surely and $\E\|T\|_{\op}^3<\infty$. Put
\begin{equation}\label{eq:moments_general}
\begin{gathered}
 B=\E T,\quad\Delta=T-B,\quad R=B^{-1},\\
 V=\E\Delta^2,\qquad D=\E(\Delta T\Delta).
\end{gathered}
\end{equation}
Then $D\succeq V\succeq0$, $\ker D=\ker V$, and, with $K_0=VD^\dagger V$,
\[
 0\preceq K_0\preceq B-I.
\]
For every $\eps>0$, define
\begin{equation}\label{eq:affine_bound}
 K_\eps=V(D+\eps I)^{-1}V,\qquad F_\eps=(B-K_\eps)^{-1}.
\end{equation}
All inverses in \cref{eq:affine_bound} exist, and
\begin{equation}\label{eq:affine_chain}
\begin{gathered}
 \E T^{-1}\succeq F_\eps\succeq R+RK_\eps R\succeq R,\\
 F_\eps-R-RK_\eps R=RK_\eps F_\eps K_\eps R\succeq0.
\end{gathered}
\end{equation}
The limit $F_0=(B-K_0)^{-1}$ is the maximal Loewner lower bound produced by the complete affine test family $P=U+\Delta W$ through
\begin{equation}\label{eq:testfamily}
 \E(P^*+P-P^*TP).
\end{equation}
For the penalized family obtained by subtracting $\eps W^*W$, the maximal bound is $F_\eps$.
\end{theorem}
\begin{proof}
The inequality $D\succeq V$ follows from $T\succeq I$. Also, $v^*Vv=\E\|\Delta v\|^2$. If $Vv=0$, then $\Delta v=0$ almost surely, which gives $Dv=0$; the reverse inclusion follows from $D\succeq V$.

Set $S=T-I$. The expected Gram matrix of the random matrices $S^{1/2}$ and $S^{1/2}\Delta$ is
\[
 \begin{pmatrix}B-I&V\\V&D-V\end{pmatrix}\succeq0.
\]
Adding $V$ to its lower diagonal block and taking the generalized Schur complement gives $VD^\dagger V\preceq B-I$. Alternatively, one may first add $\eps I$ and pass to the limit on $\operatorname{ran}V$. So $B-K_\eps\succeq I$ for every $\eps\ge0$.

The expected Gram matrix of $T^{-1/2}$, $T^{1/2}$ and $T^{1/2}\Delta$ is
\begin{equation}\label{eq:gram_three}
 \begin{pmatrix}
 \E T^{-1}&I&0\\
 I&B&V\\
 0&V&D
 \end{pmatrix}\succeq0.
\end{equation}
After adding $\eps I$ to the last diagonal block, two Schur complements yield $\E T^{-1}\succeq(B-K_\eps)^{-1}$. The resolvent identity gives
\[
 (B-K)^{-1}=R+RKR+RK(B-K)^{-1}KR
\]
for $K=K_\eps$, proving the remaining inequalities without commuting any factors.

To prove optimality in the specified family, complete the square pointwise:
\begin{equation}\label{eq:square}
 T^{-1}-(P^*+P-P^*TP)=(P-T^{-1})^*T(P-T^{-1})\succeq0.
\end{equation}
Since $\E\Delta=0$, for $P=U+\Delta W$ the penalized expected test is
\[
 U+U^*-U^*BU-U^*VW-W^*VU-W^*(D+\eps I)W.
\]
Completing the $W$ square reduces this expression to at most
\[
 U+U^*-U^*(B-K_\eps)U\preceq(B-K_\eps)^{-1}.
\]
Equality is attained by $U=F_\eps$ and $W=-(D+\eps I)^{-1}VF_\eps$. At $\eps=0$, the same computation on $\operatorname{ran}D$ uses $D^\dagger$ and $\ker D=\ker V$. It yields $U=F_0$, $W=-D^\dagger VF_0$ and the unpenalized optimum. For the penalized optimizer $P_\eps=F_\eps-\Delta(D+\eps I)^{-1}VF_\eps$, the exact residual identity is
\[
 \E T^{-1}-F_\eps
 =\E[(P_\eps-T^{-1})^*T(P_\eps-T^{-1})]+\eps W_\eps^*W_\eps.
\]
This also covers deterministic $T$, where $V=D=0$ and $F_\eps=B^{-1}$.
\end{proof}

To identify the underlying moment construction, put $E_0=(I,B)^\mathsf{T}$ and
\[
 \mathcal M=\begin{pmatrix}B&\E T^2\\\E T^2&\E T^3\end{pmatrix}.
\]
The change of test coordinates $P=U+\Delta W=(U-BW)+TW$ gives $F_0=E_0^*\mathcal M^\dagger E_0$. Indeed, $\mathcal M$ is the weighted Gram matrix for $[I,T]$, and the same completed-square maximization gives this value; the linear term lies in its range, including singular cases. This is the degree-one projection viewpoint of matrix-moment methods \cite{golub,fenu}, not a separate priority claim for abstract inverse bounds. Every PSD desired covariance inherits the Loewner comparison by taking a trace.

\subsection{Comparison with the full cubic-polynomial family}
For $y>0$, define
\begin{equation}\label{eq:cubic}
 g_3(T;y)=4yI-6y^2T+4y^3T^2-y^4T^3.
\end{equation}
The identity $T^{-1}-g_3(T;y)=(I-yT)^4T^{-1}\succeq0$ does not require $\|I-yT\|<1$. So this is a global polynomial lower bound, not a convergent-series approximation.
\begin{corollary}[Uniform comparison with all cubic parameters]\label{cor:cubic}
For every $y>0$,
\begin{equation}\label{eq:cubic_comparison}
 F_0\succeq\E g_3(T;y),\qquad
 F_\eps\succeq\E g_3(T;y)-\eps y^4I.
\end{equation}
For $A\succeq0$, $A\ne0$, the scalar cubic objective
\[
 g_A(y)=M^{-1}\tr\{A\E g_3(T;y)\}
\]
has a unique maximizer $y_*\in(0,1]$. So,
\begin{equation}\label{eq:regularized_comparison}
 \sup_{y>0}g_A(y)\le M^{-1}\tr(AF_\eps)+\eps M^{-1}\tr A.
\end{equation}
\end{corollary}
\begin{proof}
The affine test $P_y=2yI-y^2T=(2yI-y^2B)-y^2\Delta$ has expected test value $\E g_3(T;y)$. Its penalty is exactly $\eps y^4 I$, so \cref{eq:cubic_comparison} follows from \cref{thm:affine}. Differentiating under the finite-moment expectation gives
\[
\begin{aligned}
 g_A'(y)&=\frac4M\E\tr\{A(I-yT)^3\},\\
 g_A''(y)&=-\frac{12}{M}\E\tr\{AT(I-yT)^2\}\le0.
\end{aligned}
\]
The derivative is strictly decreasing across every nontrivial interval: otherwise the nonnegative quadratic integrand would vanish for all $y$ in that interval, which is impossible when $A\ne0$ and $T\succeq I$. Also $g_A'(0)>0$ and $g_A'(1)\le0$. This proves the location and uniqueness of $y_*$ and so $y_*^4\le1$.
\end{proof}

\subsection{Explicit moments for heterogeneous proper-complex Gaussian interference}
Fix an interference prefix $P\subseteq V_0$, and write
\begin{equation}\label{eq:prefix_moments}
\begin{gathered}
 S=\sum_{k\in P}x_kx_k^*,\quad T=I+S,\quad C_k=A_k/M,\\
 c_k=\tr C_k,\qquad Q=\sum_{k\in P}C_k.
\end{gathered}
\end{equation}
Then the three quantities required by \cref{thm:affine} are
\begin{align}
 B&=I+Q,\label{eq:Bgauss}\\
 V&=\sum_{k\in P}c_k C_k,\label{eq:Vgauss}\\
 D&=\sum_{k\in P}\left\{[c_k+\tr(QC_k)+c_k^2]C_k+C_k^3\right\}.\label{eq:Dgauss}
\end{align}
These formulas retain all matrix multiplication orders. A proof from complex Gaussian moments is given in \cref{app:moments}. General Wishart moment calculations are classical; \cite{wishart} treats real Wishart moments. The proper-complex formulas needed here, with a distinct covariance for every summand, are proved independently in Appendix~\ref{app:moments}.

For a desired user $i\notin P$, define
\begin{equation}\label{eq:means}
\begin{aligned}
 m_{i,P}^{\rm J}&=\frac1M\tr(A_iB^{-1}),\\
 m_{i,P}^{\rm S}&=\frac1M\tr\{A_i(R+RK_\eps R)\},\\
 m_{i,P}^{\rm A}&=\frac1M\tr(A_iF_\eps).
\end{aligned}
\end{equation}
They satisfy
\begin{equation}\label{eq:mean_order}
 m_{i,P}^{\rm J}\le m_{i,P}^{\rm S}\le m_{i,P}^{\rm A}
 \le \E\left[\frac1M\tr\{A_i(I+S)^{-1}\}\right].
\end{equation}
Different valid \emph{deterministic} lower bounds for this same mean may be maximized without any additional probability expenditure. A random lower bound that is valid only on an event cannot be substituted in \cref{eq:mean_order} without accounting for that event.

\section{A single-stage Laplace certificate}\label{sec:laplace}
Fix $i\notin P$ and write
\begin{equation}\label{eq:q_mu}
\begin{gathered}
 H_P=\left(I+\sum_{k\in P}x_kx_k^*\right)^{-1},\\
 \xi_{i,P}=x_i^*H_Px_i,\qquad \mu_{i,P}=M^{-1}\tr(A_iH_P).
\end{gathered}
\end{equation}
Choose $L_i\ge\|A_i\|_{\op}$, and let $L_P$ bound the norms of all nonzero covariance matrices in $P$. Put
\begin{equation}\label{eq:sigma}
\begin{gathered}
 r_P=\min\{M,\#\{k\in P:A_k\ne0\}\},\\
 \sigma_{i,P}^2=\frac{L_P\min\{\tr A_i^2,L_i^2 r_P\}}{2M^3}.
\end{gathered}
\end{equation}
For an empty or identically zero prefix, set $L_P=\sigma_{i,P}=0$.

\begin{lemma}[A global MGF bound for the conditional mean]\label{lem:mgf}
For every real $s$,
\begin{equation}\label{eq:mu_mgf}
 \log\E\exp\{s(\mu_{i,P}-\E\mu_{i,P})\}\le\frac{s^2\sigma_{i,P}^2}{2}.
\end{equation}
\end{lemma}
\begin{proof}
With $Z$ collecting the nonzero prefix columns and $H=(I+ZZ^*)^{-1}$, the real Frobenius gradient is
\[
 \nabla_Z\mu=-\frac2M HA_iHZ.
\]
The singular values of $HZ$ are $s/(1+s^2)\le1/2$. So
\[
 \|HA_iHZ\|_F^2\le\tfrac14\tr A_i^2,\qquad
 \|HA_iHZ\|_F^2\le\tfrac14 L_i^2r_P.
\]
The map from independent standard real Gaussian coordinates to the proper-complex columns $Z$ has squared operator norm at most $L_P/(2M)$. So the squared Lipschitz constant in those coordinates is at most \cref{eq:sigma}. The standard Gaussian logarithmic Sobolev inequality and the Herbst argument give \cref{eq:mu_mgf} for both signs of $s$ \cite{vanhandel}. This is an MGF estimate; it is not obtained by reversing a one-sided tail bound.
\end{proof}

\begin{theorem}[One-stage conditional Laplace bound]\label{thm:laplace}
Suppose $L_i>0$ and $m\le\E\mu_{i,P}$ is a deterministic nonnegative lower bound. Let
\begin{equation}\label{eq:scalar_constants}
 C=\frac{M}{L_i},\qquad a=\frac{C\sigma_{i,P}^2}{2}.
\end{equation}
For $\theta>0$ and $q>0$, define
\begin{equation}\label{eq:J}
 J_q(\theta)=C\{m\theta-a\theta^2-q(e^\theta-1)\}.
\end{equation}
Then
\begin{equation}\label{eq:laplace_tail}
 \Prob\{\xi_{i,P}<q\}\le\exp[-J_q(\theta)].
\end{equation}
For any $t>0$, the threshold and rate
\begin{equation}\label{eq:threshold}
\begin{aligned}
 q(\theta,t)&=\frac{[m\theta-a\theta^2-t/C]_+}{e^\theta-1},\\
 r(\theta,t)&=\log(1+q(\theta,t)).
\end{aligned}
\end{equation}
satisfy $\Prob\{c_i(P)<r(\theta,t)\}\le e^{-t}$. If the numerator is nonpositive, the published rate is zero and the strict bad event is empty.
\end{theorem}
\begin{proof}
Condition only on the prefix columns. The desired column remains independent Gaussian, so with $W=A_i^{1/2}H_PA_i^{1/2}/M$,
\[
 \E[e^{-u\xi_{i,P}}\mid X_P]=\det(I+uW)^{-1},\qquad u\ge0.
\]
Every eigenvalue $\lambda$ of $W$ lies in $[0,1/C]$. Concavity of $\log(1+u\lambda)$ gives its chord lower bound
\[
 \log(1+u\lambda)\ge C\lambda\log(1+u/C).
\]
So, setting $\theta=\log(1+u/C)$,
\[
 \E[e^{-u\xi_{i,P}}\mid X_P]\le e^{-C\theta\mu_{i,P}}.
\]
Average this inequality over the prefix and apply \cref{eq:mu_mgf} with $s=-C\theta$. Since $\theta\ge0$ and $\E\mu_{i,P}\ge m$,
\begin{equation}\label{eq:composed_mgf}
 \log\E e^{-u\xi_{i,P}}
 \le-Cm\theta+\frac{C^2\sigma_{i,P}^2\theta^2}{2}.
\end{equation}
Exponential Markov inequality, with $u=C(e^\theta-1)$, proves \cref{eq:laplace_tail}. For a positive numerator in \cref{eq:threshold}, $J_q(\theta)=t$. The zero-threshold case is handled by nonnegativity of $\xi$, not by pretending that $J_0(\theta)\ge t$.
\end{proof}

Unlike a two-stage construction, \cref{thm:laplace} does not first reserve probability for a lower deviation of $\mu$ and then reserve a second probability for a conditional quadratic-form deviation. The Gaussian prefix MGF is integrated directly. This removes one risk split, but does not imply universal numerical domination over every possible two-stage bound with different inputs.

\subsection{Grouped interference supersets and an entire inner box}
Partition the users into nonempty groups $G_1,\ldots,G_J$, and fix a statistical group order $\pi$. Define, for $i\in G_{\pi(j)}$,
\begin{equation}\label{eq:superprefix}
 P_i^\pi=\left(\bigcup_{h<j}G_{\pi(h)}\right)\cup(G_{\pi(j)}\setminus\{i\}).
\end{equation}
These are interference \emph{supersets} of the prefixes in any exact addition chain that respects $\pi$.
\begin{theorem}[Grouped rate-box certificate]\label{thm:box}
For each nonzero desired user, fix $(m_i,\sigma_i^2,L_i,\theta_i,t_i)$ as in \cref{thm:laplace} for the prefix $P_i^\pi$, and let $r_i$ be given by \cref{eq:threshold}. Zero-covariance users are assigned rate zero. If
\begin{equation}\label{eq:user_risk}
 \sum_{i:A_i\ne0}e^{-t_i}\le\eta,
\end{equation}
then
\begin{equation}\label{eq:boxprob}
 \Prob\left\{\prod_{i=1}^K[0,r_i]\ \subseteq\ \calC(X)\right\}\ge1-\eta.
\end{equation}
If the covariance and all design parameters are identical within each group, the computation uses $J$ states, but the risk remains $\sum_j n_j e^{-t_j}$, where $n_j=|G_j|$.
\end{theorem}
\begin{proof}
By \cref{thm:laplace} and the union bound, with probability at least $1-\eta$, every $c_i(P_i^\pi)\ge r_i$. Fix an addition order respecting the groups. Its actual prefix $P_i^{\rm chain}$ is contained in $P_i^\pi$, so $c_i(P_i^{\rm chain})\ge c_i(P_i^\pi)\ge r_i$. So a genuine greedy MAC vertex dominates $r$ coordinatewise. Downward closure of \cref{eq:rank} proves that the whole box is feasible. No independence between different edge events is used.
\end{proof}

The last group has the all-interference prefix $V_0\setminus\{i\}$; earlier groups see fewer interferers. A common group covariance does not imply identical instantaneous channels. The method counts every actual user event. It only reduces the statistical calculations.

\begin{remark}[Statistical selection and probability scope]\label{rem:scope}
The group order, risk vector, mean-bound choice and scalar parameters may be optimized using the known deterministic covariance matrices before observing the current fading realization. The final choice then defines one deterministic event to which \cref{thm:box} applies. Iterations of that statistical optimization do not themselves consume additional risk. By comparison, boxes obtained from different risk vectors cannot be mixed after observing the current channel and still be declared jointly safe at the original risk level. A joint event or an additional union bound would be required. The present grouped-SIC theorem does not authorize risk optimization from training data correlated with the current channel.
\end{remark}

\subsection{Transporting a better mean at unchanged risk}
The affine mean can be inserted without rerunning a rate optimizer. With fixed $C,a,\theta,t$ and $m_1\ge m_0$, if a positive threshold $q_0$ obeys $J_{q_0}^{(m_0)}(\theta)\ge t$, then
\begin{equation}\label{eq:transport}
 q_1=q_0+\frac{(m_1-m_0)\theta}{e^\theta-1}
\end{equation}
obeys $J_{q_1}^{(m_1)}(\theta)=J_{q_0}^{(m_0)}(\theta)$. An upper enclosure of the denominator gives a conservative increment in verified arithmetic. This proves a same-parameter improvement of the threshold, not optimality of the newly enlarged design family.

\section{Convex statistical design and complete scalar quality bounds}\label{sec:design}
For exact groups, write $n_j=|G_j|$ and fix $\tau_j>0$, $w_j>0$. We maximize the shifted proportional-fair utility
\begin{equation}\label{eq:utility}
 U(r)=\frac1M\sum_{j=1}^J n_jw_j\log(\tau_j+r_j).
\end{equation}
The normalization is by the physical antenna number $M$, not by $J$. All experiments use $w_j=1$ and $\tau_j=10^{-3}$; the spatial-correlation suite also varies $K/M$. Mean rates are averaged over $K$, but utility is normalized by $M$.

\subsection{A fixed-parameter convex subproblem}
For fixed $\theta_j$, the untruncated threshold in \cref{eq:threshold} is affine and decreasing in $t_j$. The constraints $\sum_jn_je^{-t_j}\le\eta$ and $0\le r_j\le\log(1+q_j(t_j))$, restricted to $q_j(t_j)\ge0$, so define a convex design. This convex subproblem provides an initialization, with nonnegative thresholds enforced explicitly. The more flexible construction below eliminates $\theta$ and states its exact convexity domain.

\subsection{The complete positive-axis Chernoff optimization}
For fixed paid risk $t>0$, let $N(\theta)=m\theta-a\theta^2-b$ with $b=t/C>0$. If $a>0$, a positive threshold exists if and only if $m>0$ and $m^2-4ab>0$. Within that positive interval, the derivative numerator of $N(\theta)/(e^\theta-1)$ is
\begin{equation}\label{eq:theta_derivative}
\begin{aligned}
 Z(\theta)&=N'(\theta)(e^\theta-1)-N(\theta)e^\theta,\\
 Z'(\theta)&=-2a(e^\theta-1)-N(\theta)e^\theta<0.
\end{aligned}
\end{equation}
The signs at the two ends of the positive interval are opposite, so there is a unique global positive maximizer. It lies before $m/(2a)$. If $a=0$ and $m>0$, it lies in $(b/m,b/m+1)$. The remaining cases give a zero bound. 

A sign-certified bracket $[\theta_L,\theta_U]$ around that maximizer also produces a full-axis upper bound. If $E_L\le e^{\theta_L}$ and $E_L>1$, then
\begin{equation}\label{eq:theta_upper}
 \sup_{\theta>0}\frac{[N(\theta)]_+}{e^\theta-1}
 \le\min\left\{
 \frac{\max_{[\theta_L,\theta_U]}N}{E_L-1},\,
 \frac{N'(\theta_L)}{E_L}\right\}.
\end{equation}
The second term uses the stationary identity $q_*=N'(\theta_*)e^{-\theta_*}$ and monotonicity before the quadratic vertex. A sampled maximum without the bracket and endpoint argument would not be an upper certificate.

\subsection{Eliminating the Chernoff parameter}
For $0<q<m$, define the optimized exponent
\begin{equation}\label{eq:optimized_I}
 I(q)=\sup_{\theta\ge0}J_q(\theta).
\end{equation}
Since $J_q''(\theta)=-C(2a+qe^\theta)<0$, its unique optimizer satisfies
\begin{equation}\label{eq:qtheta}
 q(\theta)=(m-2a\theta)e^{-\theta},\qquad
 0<\theta<\theta_v:=\frac{m}{2a},
\end{equation}
with $\theta_v=\infty$ if $a=0$. This map is strictly decreasing from $m$ to zero. Define $\delta(q)=e^{-I(q)}$. It is a valid failure upper bound, but it is not globally convex in general.

\begin{theorem}[Endpoint-checkable convex Chernoff bands]\label{thm:band}
Set $d=Cm$ and $\kappa=C^2\sigma^2$. Let $0<\theta_L<\theta_U<\theta_v$. The risk cost $\delta(q)$ is convex on the corresponding interval
\begin{equation}\label{eq:qband}
 \mathcal Q=[q(\theta_U),q(\theta_L)]
\end{equation}
if and only if
\begin{equation}\label{eq:band_criterion}
\begin{gathered}
 G(\theta_L)\ge1,\qquad G(\theta_U)\ge1,\\
 G(\theta)=(1-e^{-\theta})^2[d+\kappa(1-\theta)].
\end{gathered}
\end{equation}
For independently verified group bands $\mathcal Q_j$, the joint design
\begin{equation}\label{eq:joint_problem}
\begin{aligned}
 P_{\rm band}=\max_{q_j\in\mathcal Q_j}\quad&
 \frac1M\sum_jn_jw_j\log[\tau_j+\log(1+q_j)]\\
 \text{subject to}\quad&\sum_jn_j\delta_j(q_j)\le\eta.
\end{aligned}
\end{equation}
is a convex problem with a strictly concave objective. Its final deterministic output gives a box certificate by \cref{thm:box}.
\end{theorem}
\begin{proof}
Use $u=C(e^\theta-1)$ and write the MGF upper function from \cref{eq:composed_mgf} as
\[
 \psi(u)=-Cm\theta+\tfrac12 C^2\sigma^2\theta^2.
\]
On the domain in \cref{eq:qtheta},
\[
 \psi''(u)=\frac{d+\kappa(1-\theta)}{C^2e^{2\theta}}>0.
\]
The envelope identities for \cref{eq:optimized_I} are $I'(q)=-u$ and $I''(q)=1/\psi''(u)$. So
\begin{equation}\label{eq:delta_curvature}
 \delta'(q)=u\delta(q)>0,\qquad
 \delta''(q)=\delta(q)\{u^2-1/\psi''(u)\}.
\end{equation}
So pointwise convexity is exactly $G(\theta)\ge1$. Also,
\[
 G'(\theta)=(1-e^{-\theta})H(\theta),\quad
 H(\theta)=e^{-\theta}[2d+\kappa(3-2\theta)]-\kappa.
\]
When $\kappa>0$ and $\theta<d/\kappa$, $H'(\theta)=e^{-\theta}[-2d-5\kappa+2\kappa\theta]<0$. So $G$ has at most one interior maximum and no interior minimum. For $\kappa=0$, $G$ is strictly increasing. This proves the endpoint characterization. The risk sublevel set in \cref{eq:joint_problem} is then convex. The increasing concave composition $q\mapsto\log[\tau+\log(1+q)]$ is strictly concave, proving the optimization statement. Also, $n_j\ge1$ and $\eta<1$ imply $\delta_j(q_j)<1$, so the paid exponents are positive.
\end{proof}

Near $q=m$, $\theta\downarrow0$ and $G(\theta)\to0$. This supplies an immediate counterexample to any global-convexity argument based only on convexity of $I$. The band restriction is substantive. The rational examples use the declared band $[3\theta_j^0/4,5\theta_j^0/4]$, constructed from a uniform-risk solution and admitted by exact endpoint and membership checks. The spatial suite uses the same rule numerically and records unavailable bands instead of asserting their feasibility. 

\subsection{A complete dual certificate on the declared band}\label{sec:dual}
Let $F_j(q)=w_j\log[\tau_j+\log(1+q)]$. For any $\lambda\ge0$,
\begin{equation}\label{eq:band_dual}
 D(\lambda)=\lambda\eta+
 \sum_jn_j\sup_{q\in\mathcal Q_j}\{F_j(q)/M-\lambda\delta_j(q)\}
 \ge P_{\rm band}.
\end{equation}
Each scalar supremum has a strictly concave objective. The response is determined by the decreasing function
\[
 h_j(q)=\frac{F_j'(q)}{M\delta_j'(q)};
 \qquad h_j'(q)=\frac{F_j''\delta_j'-F_j'\delta_j''}{M(\delta_j')^2}<0.
\]
Responses clip to the band endpoints, and otherwise solve $h_j(q)=\lambda$. This is separable convex duality \cite{boyd} applied on the proved band. A nested scalar solve proposes a multiplier and thresholds. Feasibility is checked independently. Degenerate all-endpoint risk plateaus need not have a unique multiplier, even though the primal objective is strictly concave.

A numerical solution of the scalar supremum is unnecessary for a rigorous upper bound. Let $\ell(q)=F_j(q)/M-\lambda\delta_j(q)$, and suppose at $\bar q\in[q_L,q_U]$ one has verified $\ell(\bar q)\le v^U$ and $d^L\le\ell'(\bar q)\le d^U$. Then
\begin{equation}\label{eq:tangent_certificate}
 \sup_{[q_L,q_U]}\ell
 \le v^U+\max\{d^L(q_L-\bar q),d^U(q_U-\bar q)\}.
\end{equation}
This is a complete interval supremum bound, not a Lagrangian value at a trial point. When the exact band endpoints are enclosed numerically, the negative displacement must use the outer lower endpoint and the positive displacement the outer upper endpoint. All terms are multiplied by their actual $n_j$, and $\lambda\eta$ is added exactly once.

For a verified point with utility lower bound $U^L$, the difference $D^U-U^L$ bounds the gap to \emph{the original fixed-band problem}. Changing the mean, MGF proxy, group order or band creates a new design problem; a previous gap cannot be inherited.

\section{Algorithm and independent numerical verification}\label{sec:algorithm}
\subsection{Finite-dimensional computation without subset enumeration}
For a fixed group order, compute \cref{eq:Bgauss,eq:Vgauss,eq:Dgauss} and \cref{eq:sigma} once per distinct desired-group/prefix pair. The regularized affine mean requires the inverses of $B$, $D+\eps I$ and $B-K_\eps$. Floating-point calculations propose $\theta$, paid risks and a dual multiplier. For the rational-model experiments, the independent verifier accepts a certificate only after checking the matrix and scalar inequalities in the original formulas. The dense spatial suite uses double-precision evaluations; the rational-model verifier uses directed arithmetic enclosures.

\begin{algorithm}[t]
\caption{Affine-Laplace grouped rate certification}\label{alg:main}
\begin{algorithmic}[1]
\Require Covariances $A_i$, a fixed group order $\pi$, physical dimension $M$, risk $\eta\in(0,1)$, and $\eps>0$
\Ensure A verified rate box; otherwise an explicit failure/unknown status
\State Verify $A_i\succeq0$ and $A_i\preceq L_i I$ using admissible input certificates.
\For{each distinct desired-group/prefix state}
 \State Form its actual prefix counts, excluding the desired user.
 \State Compute $B,V,D$ from \cref{eq:Bgauss,eq:Vgauss,eq:Dgauss}.
 \State Obtain $m_i=M^{-1}\tr\{A_i(B-V(D+\eps I)^{-1}V)^{-1}\}$.
 \State Compute $\sigma_i^2$ from \cref{eq:sigma}, retaining the physical $M$.
\EndFor
\State Set an initial uniform paid risk $t_i>\log(K/\eta)$ and propose the unique optimal $\theta_i$ using \cref{eq:theta_derivative}.
\State Optionally propose a fixed-$\theta$ risk allocation on the nonnegative branch.
\State Optionally select one declared band per group and verify \cref{eq:band_criterion} at both endpoints.
\State On admitted bands, propose a joint design and multiplier using \cref{eq:joint_problem,eq:band_dual}.
\State Rebuild rational thresholds and rates with conservative exponential and logarithmic enclosures.
\State Verify $J_{q_i}(\theta_i)\ge t_i$, $r_i\le\log(1+q_i)$, and $\sum_i e^{-t_i}\le\eta$.
\State Recompute a complete dual upper bound by \cref{eq:tangent_certificate}; report its domain explicitly.
\State Return one complete accepted statistical design and the reverse of its addition order for SIC.
\end{algorithmic}
\end{algorithm}

For $J$ exact covariance types, caching their squares/cubes and using trace inner products gives $O(JM^3+J^2M^2)$ dense work for the $J$ group states and $O(JM^2)$ storage. Without reusable types there can be $K$ distinct states, so type compression is not assumed for arbitrary inputs. Exact repeated blocks replace deterministic matrix dimension $M$ by $d$; physical normalization and user-risk counts remain unchanged. Scalar design uses $J$ responses inside a multiplier search. These arithmetic counts exclude rational bit complexity. They contain no user-subset or group-permutation enumeration.

The compression concerns deterministic expectations. The actual random matrix $\sum_i x_ix_i^*$ is \emph{not} block diagonal under repeated-block covariances. The simulation so uses the full $M\times K$ channel, instead of replacing it by a small random MAC.

\subsection{What the exact verifier checks}\label{sec:verifier}
The independent verifier uses standard-library rational arithmetic. It checks covariance PSD and norm bounds by Schur elimination, recomputes the Gaussian moments, multiplies inverse witnesses back on both sides, and verifies the affine Loewner comparison. Binary64 proposals are interpreted as exact integer ratios, not as exact real solutions of an optimizer.

Exponential and logarithm enclosures use analytic series remainders, range reduction and 160-bit outward dyadic rounding. The probability exponent uses an upper bound on $e^\theta-1$; published rates use a lower bound on $\log(1+q)$; the complete risk sum uses upper bounds on $e^{-t_i}$. For the dual, an inverse-root enclosure at the final published $q$ gives $I^L\le I\le I^U$, so $e^{-I^U}\le\delta\le e^{-I^L}$. The negative dual term uses the lower risk bound, and \cref{eq:tangent_certificate} covers the entire declared band, not a smaller candidate interval. Complete arithmetic rules and tests accompany the supplementary software.

Acceptance verifies these inequalities for the declared rational model. It is not a proof-assistant formalization of Python or a certificate that a physical device has the specified covariance. Dense spatial calculations are explicitly not labeled exact arithmetic certificates.

\section{Numerical evaluation}\label{sec:experiments}
\subsection{Protocol and comparison methods}
Two complementary suites separate arithmetic validation from physical-model breadth. The first retains sixteen exact rational model/order/risk configurations and eight methods per configuration, for 128 replayable certificates. The second uses 27 full-array complex spatial-correlation configurations, with eight methods each. The primary comparisons use group order $(0,2,1)$, fixed from statistics before fading is observed; the additional order study tests all six permutations. The comparison uses the same covariance, group order and joint risk target within each row. No method is selected using validation channels.

The analytical ablations use Jensen, the best globally bracketed cubic mean, or the affine mean, each with either a two-stage risk split or the one-stage exponent. The two-stage comparator optimizes a bounded scalar split and retains the equal split as a fallback; its full derivation is supplied in the technical supplement. This is an ablation of the two-stage bound. A two-stage affine-mean comparator is included in the spatial suite to isolate the Laplace interface from the mean improvement. Joint-band optimization maximizes shifted-log utility, not arithmetic mean rate. Unavailable bands revert to the complete one-stage affine design.

The unprotected DE comparator is the leave-one-user fixed-point marginal $\log(1+d_i)$ for each grouped prefix, with
\begin{equation}\label{eq:de_baseline}
 d_j=\frac1M\tr\!\left[A_j\left(I+\sum_h\frac{n_h^P A_h}{M(1+d_h)}\right)^{-1}\right].
\end{equation}
This uses the correlated-MAC DE principle \cite{couillet,wen}; it is not labeled a finite-dimensional outage certificate. Its failure of a sufficient grouped-edge test is not, by itself, a proof of violation of some MAC subset constraint.

\subsection{Exact rational noncommuting model}
Let $M\in\{64,128,256,512\}$, $K=M$, and $n=(\lfloor K/3\rfloor,\lfloor K/3\rfloor,K-2\lfloor K/3\rfloor)$. Set $A_j=\gamma I_{M/4}\otimes\mathsf A_j$ with
\[
 \mathsf A_j=U_j\operatorname{diag}(v_j)U_j^*,
\]
where $v_0=(.08,.02,0,0)$, $v_1=(1,.15,.04,.01)$ and $v_2=(.5,.15,.02,0)$. These terminating decimals are exact rationals. With $R_{ab}(c,s)$ the identity except for a real planar rotation on zero-based indices $(a,b)$,
\begin{align*}
 U_0&=I_4,\\
 U_1&=R_{01}(3/5,4/5)R_{12}(5/13,12/13)R_{23}(3/5,4/5),\\
 U_2&=R_{03}(5/13,12/13)R_{12}(3/5,4/5)R_{02}(3/5,4/5).
\end{align*}
The Gaussian channels are proper complex even though these covariance entries are real. The twelve primary configurations combine the four dimensions with $\gamma\in\{.1,1,10\}$ and $\eta=.05$. Four additional order/risk configurations and all exact matrices are provided in the companion data. The regularizer is $\eps=2^{-40}$. Deterministic block compression does not compress the random channel used for validation.

\begin{table}[t]
\centering\small
\caption{Exact-model certified mean rates at $\gamma=1$, $\eta=.05$ (nat/user/use). Rounded values display rigorously accepted rates.}\label{tab:exactrates}
\begin{tabular}{@{}lrrrr@{}}\toprule
Method & 64 & 128 & 256 & 512\\\midrule
Two-stage Jensen & .037169&.054838&.070092&.082644\\
Two-stage cubic & .038901&.056962&.072490&.085223\\
One-stage Jensen & .042857&.058466&.072230&.083845\\
One-stage cubic & .044657&.060611&.074633&.086424\\
One-stage affine & .044786&.060768&.074812&.086617\\
Joint-band affine & .045010&.060918&.074911&.086680\\\bottomrule
\end{tabular}
\end{table}

Table~\ref{tab:exactrates} separates the main effects. Joint-band rates improve by $15.7\%,6.9\%,3.3\%$ and $1.7\%$ over the implemented two-stage cubic baseline as $M$ increases. The additional mean-rate gain from joint risk optimization is much smaller. So the evidence supports the analytical mean and Laplace construction more strongly than it supports optimization as the source of a large throughput gain. All twelve primary joint designs have positive rates, and the sixteen configurations' 128 method certificates pass independent rational replay. The joint-band dual gaps at unit scale are between $2.07\times10^{-8}$ and $8.11\times10^{-8}$ in the stated utility units, only for their respective declared bands.

\subsection{Full-array spatial correlation and load variation}
To remove exact repeated blocks, use a tapered exponential spatial model, motivated by the exponential-correlation literature \cite{choi}. For antenna $m\in\{0,\ldots,M-1\}$, define
\begin{align}
 v_j(m)&=1+s_j\left(\frac{2m}{M-1}-1\right),\nonumber\\
 z_j(m)&=v_j(m)e^{\mathrm i\phi_jm},\nonumber\\
 [T_{\rho_j}]_{mn}&=\rho_j^{|m-n|},\nonumber\\
 A_j&=\frac{\gamma p_j\diag(z_j)T_{\rho_j}\diag(z_j)^*}{M^{-1}\sum_m v_j(m)^2}.
 \label{eq:spatial}
\end{align}
Here $p=(.2,1,.5)$, $s=(.10,-.15,.20)$ and $\phi=(0,\pi/3,-\pi/4)$. Moderate correlation uses $\rho=(.15,.35,.55)$; strong correlation uses $(.4,.65,.85)$. The tapers and phase profiles produce nonzero commutators. The dimensionless ratio $\|A_iA_j-A_jA_i\|_F/(2\|A_i\|_{\rm op}\|A_j\|_F)$ is small (maximum $.0085/.0059$ for moderate and $.0254/.0171$ for strong correlation at $M=64/128$). The theory allows stronger noncommutativity; these spatial tests cover modest noncommutativity. The normalized trace is exactly $\gamma p_j$ in the mathematical model. The analytic norm upper bound used in every probability formula is
\begin{equation}\label{eq:spatial_norm}
 L_j=\frac{\gamma p_j(1+|s_j|)^2}{M^{-1}\sum_m v_j(m)^2}\frac{1+\rho_j}{1-\rho_j}.
\end{equation}
The Toeplitz row-sum bound and congruence prove \cref{eq:spatial_norm}; no sample-fitted norm is inserted. This is a synthetic spatial model, not a calibrated propagation measurement or a 3GPP model.

The common scale $\gamma\in\{.1,1,10\}$ corresponds to $-10$, $0$, and $10$ dB relative to unit scale; it is not a common received SNR because the group powers differ. The reported tabular rates use nat/user/use, while figures explicitly marked bits/s/Hz divide by $\log 2$. Moderate-correlation tests combine $M\in\{64,128\}$, $K/M\in\{.5,1,2\}$ and $\gamma\in\{.1,1,10\}$ at $\eta=.05$. Three more tests at $(M,K,\gamma)=(128,128,1)$ use $\eta\in\{.1,.01,.001\}$. Six strong-correlation tests cover both $M$ and all three loads at unit scale. All 216 method rows, including zero-rate outcomes and four unavailable-band cases, are retained. Dense linear algebra, exponent evaluations and inversions in this suite use double precision: they assess analytical performance and numerical residuals but do not inherit the rational suite's exact replay status.

\begin{table*}[t]
\centering\small
\caption{Full-array unit-scale mean rates, $\eta=.05$. ``Joint'' falls back to the complete one-stage affine design when its band is unavailable. Utility optimization need not maximize the displayed mean.}\label{tab:spatialrates}
\begin{tabular}{@{}llrrrrrrr@{}}\toprule
Correlation & $(M,K)$ & \shortstack{Two-stage\\cubic} & \shortstack{Two-stage\\affine} & \shortstack{One-stage\\Jensen} & \shortstack{One-stage\\cubic} & \shortstack{One-stage\\affine} & Joint & \shortstack{DE\\unprotected}\\\midrule
Moderate & $(64,32)$ & 0.138101 & 0.140327 & 0.149048 & 0.159404 & 0.161654 & 0.161857 & 0.383957\\
Moderate & $(64,64)$ & 0.103676 & 0.106871 & 0.112401 & 0.124551 & 0.127859 & 0.128159 & 0.348471\\
Moderate & $(64,128)$ & 0.062462 & 0.065523 & 0.071652 & 0.080829 & 0.084227 & 0.084422 & 0.291762\\
Moderate & $(128,64)$ & 0.194594 & 0.197271 & 0.195563 & 0.207556 & 0.210218 & 0.210525 & 0.384044\\
Moderate & $(128,128)$ & 0.154925 & 0.158769 & 0.154124 & 0.168244 & 0.172094 & 0.172450 & 0.347314\\
Moderate & $(128,256)$ & 0.105900 & 0.110099 & 0.107357 & 0.118884 & 0.123173 & 0.123538 & 0.291203\\
Strong & $(64,32)$ & 0.046054 & 0.048223 & 0.063521 & 0.070262 & 0.073126 & 0.069653 & 0.356783\\
Strong & $(64,64)$ & 0.029014 & 0.031103 & 0.041715 & 0.046303 & 0.049738 & 0.046951 & 0.310459\\
Strong & $(64,128)$ & 0.018311 & 0.018920 & 0.024438 & 0.025927 & 0.028313 & 0.028313 & 0.248059\\
Strong & $(128,64)$ & 0.091935 & 0.095870 & 0.104879 & 0.114361 & 0.118606 & 0.117017 & 0.356756\\
Strong & $(128,128)$ & 0.060335 & 0.064983 & 0.072182 & 0.078633 & 0.084123 & 0.082169 & 0.308137\\
Strong & $(128,256)$ & 0.034815 & 0.038289 & 0.044804 & 0.046844 & 0.051828 & 0.049982 & 0.247032\\
\bottomrule
\end{tabular}
\end{table*}

Table~\ref{tab:spatialrates} shows that the mean improvement and the one-stage effect remain visible without repeated blocks. Strong correlation greatly reduces the analytical rates. This is partly the price of the global norm/MGF bounds, not evidence that the actual channel capacity vanishes. For example, in the strong $(64,32)$ case, joint utility design has a lower mean rate than the uniform-risk affine point, but it improves the design objective. We report both results. For four of 27 joint-band attempts, the complete one-stage affine point is used.

\subsection{Sensitivity to group order and individual covariances}
The group order affects both the interference envelope and the certified rate vector. We evaluated all six permutations of three covariance groups for $M=64,128$, $K=M$, $\gamma=1$, and $\eta=.05$. Table~\ref{tab:orders} reports the best and worst utility among all six orders for each of four configurations. The full 24 order comparisons, including certified means and risk checks, appear in the supplement. Order $(0,2,1)$ has the highest utility in three cases. At $M=64$ with strong correlation, $(2,0,1)$ is better by about $.0034$.
\begin{table}[t]\centering\small
\caption{Complete six-order sensitivity summarized by best and worst shifted-log utility ($K=M$, $\gamma=1$, $\eta=.05$).}\label{tab:orders}
\setlength{\tabcolsep}{3pt}
\begin{tabular}{@{}lcrcr@{}}\toprule
Case & Best order & Best $U$ & Worst order & Worst $U$\\\midrule
Moderate $M=64$ & $(0,2,1)$ & $-2.1336$ & $(1,2,0)$ & $-2.2532$\\
Moderate $M=128$ & $(0,2,1)$ & $-1.8386$ & $(1,2,0)$ & $-1.9434$\\
Strong $M=64$ & $(2,0,1)$ & $-3.5977$ & $(1,2,0)$ & $-3.7174$\\
Strong $M=128$ & $(0,2,1)$ & $-2.7843$ & $(1,2,0)$ & $-2.8856$\\\bottomrule
\end{tabular}\end{table}

We also tested $J=K$ distinct full-array user covariances. The rates at $M=K=24,48,72,128$ are $.080998,.135971,.170357,.217685$ nat/user/use, with every user assigned a positive rate. Table~\ref{tab:unique} measures the analytical design and one sampled SIC-chain evaluation on the same Intel Xeon Platinum 8573C host with one BLAS thread. Both receive the covariance factors as input; matrix construction and Cholesky setup are excluded from this timing comparison. Analytical design time is the median of three warm runs, and sample time averages 36 independent draws. Costs become comparable after about 14, 30, 45, 86 channel evaluations. Direct analytical computation takes $O(KM^3)$ dense operations, while a generated $K=M$ channel with sequential SIC evaluation takes $O(KM^2)$. Thus a lower design cost requires few distinct statistical states or a calibration count large relative to this cost ratio. At $M=72$, 2000 independent held-out channels produced zero observed grouped-edge violations for a fixed design, with one-sided 95\% binomial upper limit $.001497$ at target $\eta=.05$.
\begin{table}[t]\centering\small
\caption{Measured $J=K$ design and sampling times on the same Intel Xeon Platinum 8573C host, one BLAS thread. Covariances and Cholesky factors are precomputed.}\label{tab:unique}
\setlength{\tabcolsep}{3pt}
\begin{tabular}{@{}rrrrr@{}}\toprule
$M=K$ & Rate (nat) & Design (s) & One draw (ms) & Cost ratio\\\midrule
24&.0810&.024&1.68&14\\
48&.1360&.141&4.76&30\\
72&.1704&.509&11.39&45\\
128&.2177&2.652&30.66&86\\\bottomrule
\end{tabular}\end{table}

\subsection{Matched-information sample-calibration comparisons}\label{sec:calibration}
Fix the statistics-only DE direction $b_i=\log(1+d_i)>0$ and group order. For a channel let $Z(X)=\min_i c_i(P_i^\pi)/b_i$. Given $N$ independent calibration scores, publish $a_Nb$, where $a_N=\min(1,Z_1,\ldots,Z_N)$. This scalar method does not implement the general scenario optimizer in \cite{campi}; it is a classical order-statistic/tolerance construction \cite{wilks}.

Two different guarantees must be distinguished. If $Z_0$ is an independent future score, exchangeability gives
\begin{equation}\label{eq:scenario_marginal}
 \Prob_{{\rm cal},X}\{Z_0<a_N\}\le\frac1{N+1}.
\end{equation}
The $N+1$ strict-minimum events are disjoint and have equal probabilities. Clipping $a_N$ at one can only reduce the event. Ties cause no difficulty. So $N=\lceil1/\eta\rceil-1$ suffices for a \emph{marginal} budget $\eta$. This requires a number of samples of order $1/\eta$; for example, at $\eta=10^{-5}$, the sample-minimum benchmark needs at least $99\,999$ calibration draws to obtain that marginal guarantee. At $\eta=.05$, the same marginal bound needs 19 samples; the 146-sample tolerance study answers a different conditional-confidence question.

The separate tolerance guarantee is
\begin{equation}\label{eq:scenario}
 \Prob_{\rm cal}\{\Prob_X(Z_0<a_N\mid{\rm cal})>\epsilon\}
 \le(1-\epsilon)^N.
\end{equation}
For a sample minimum to have a lower-tail mass exceeding $\epsilon$, all samples must avoid that tail. Quantile approximation proves the inequality also for atoms. With $\epsilon=\beta=.025$, $N=146$ gives confidence at least $1-\beta$ in conditional risk at most $\epsilon$. Its stronger marginal bound from \cref{eq:scenario_marginal} is $1/147$. By comparison, the analytical design is deterministic given the covariances and has no calibration lottery. Its guarantee is directly over the future channel. 

Both methods know the same covariances. Calibration channels here are \emph{generated} from that known model, so the comparison does not assume that the scenario method needs extra physical channel measurements. Sampling, factorization and direction-design costs are counted. Distribution shift and covariance learning are outside both comparisons.

Table~\ref{tab:scenario} reports 12 independent calibration replicates per case, with nested sample sizes $19,49,99,146$. Designs are frozen before a separate set of 500 validation channels per case. The $N=19$ column matches the analytical 5\% marginal budget; the $N=146$ column additionally provides the stated tolerance confidence. Sample calibration attains higher rates in these settings, with a sampling cost that increases with the required reliability.
\begin{table}[t]\centering\small
\caption{Matched-information rates at analytical $\eta=.05$. M/S: moderate/strong correlation. Calibration columns are means over 12 independent calibrations; SD is between-calibration dispersion, not a confidence interval.}\label{tab:scenario}
\setlength{\tabcolsep}{2.5pt}\begin{tabular}{@{}lrrrr@{}}\toprule
Case&Analytical&SC-19&SD-19&SC-146\\\midrule
M $(64,32)$&0.161857&0.250217&0.012613&0.232347\\
M $(64,128)$&0.084422&0.180163&0.006651&0.169551\\
M $(128,128)$&0.172450&0.248882&0.005770&0.232866\\
S $(128,128)$&0.082169&0.184230&0.007657&0.166565\\
\bottomrule\end{tabular}\end{table}

For the strong $(128,128)$ case, the average held-out failure frequency of SC-19 is $.06083$ across the 12 calibrations. This does not contradict its 5\% marginal theorem: realized conditional risks vary, and all designs share 500 test channels. These method/replicate observations must not be pooled as independent Bernoulli trials. The supplement reports individual calibration counts and the full sample-size curves.

\subsection{Rate versus calibration cost at lower outage targets}\label{sec:tradeoff}
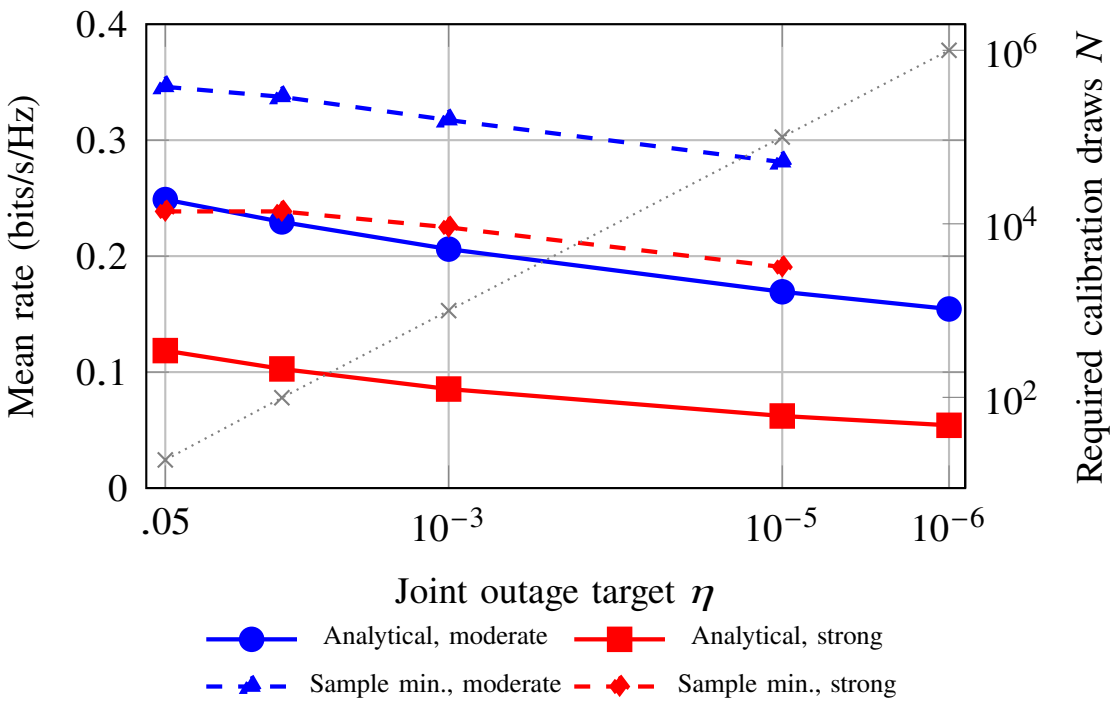
\begin{figure}[t]
\centering
\begin{tikzpicture}
\begin{axis}[name=rateaxis,width=.87\columnwidth,height=4.65cm,xmode=log,log basis x=10,x dir=reverse,
 xmin=8e-7,xmax=.065,ymin=0,ymax=.40,grid=major,
 xlabel={Joint outage target $\eta$},ylabel={Mean rate (bits/s/Hz)},
 tick label style={font=\scriptsize},label style={font=\scriptsize},
 legend style={font=\tiny,at={(.5,-.25)},anchor=north,draw=none,fill=none,legend columns=2},
 xtick={1e-6,1e-5,.001,.05},xticklabels={$10^{-6}$,$10^{-5}$,$10^{-3}$,$.05$}]
\addplot[thick,mark=*,blue] coordinates {(.05,.248793)(.01,.229502)(.001,.206061)(.00001,.169257)(.000001,.154429)};
\addlegendentry{Analytical, moderate}
\addplot[thick,mark=square*,red] coordinates {(.05,.118545)(.01,.102739)(.001,.085400)(.00001,.062167)(.000001,.054130)};
\addlegendentry{Analytical, strong}
\addplot[thick,dashed,mark=triangle*,blue] coordinates {(.05,.345981)(.01,.337348)(.001,.317309)(.00001,.281032)};
\addlegendentry{Sample min., moderate}
\addplot[thick,dashed,mark=diamond*,red] coordinates {(.05,.238564)(.01,.238564)(.001,.224802)(.00001,.190565)};
\addlegendentry{Sample min., strong}
\end{axis}
\begin{axis}[at={(rateaxis.south west)},anchor=south west,width=.87\columnwidth,height=4.65cm,xmode=log,log basis x=10,x dir=reverse,
 xmin=8e-7,xmax=.065,axis x line=none,axis y line*=right,ymode=log,
 ymin=9,ymax=2e6,grid=none,ylabel={Required calibration draws $N$},
 tick label style={font=\scriptsize},label style={font=\scriptsize},
 ytick={1e2,1e4,1e6},yticklabels={$10^2$,$10^4$,$10^6$}]
\addplot[gray,densely dotted,mark=x,mark options={solid}] coordinates {(.05,19)(.01,99)(.001,999)(.00001,99999)(.000001,999999)};
\end{axis}
\end{tikzpicture}
\caption{Analytical and sample-minimum rates in synthetic spatial channels. Solid: analytical; dashed: measured samples through $\eta=10^{-5}$; gray dotted (right axis): required $N$ for marginal-risk calibration, including an unmeasured $10^{-6}$ count. Rates are bits/s/Hz per user.}\label{fig:tradeoff}
\end{figure}

Figure~\ref{fig:tradeoff} compares moderate and strong full-array channels with $M=K=128$ and common scale $\gamma=1$ (0 dB relative to unit scale). The one-stage affine group certificate and joint-band certificate use the fixed statistical order $\pi=(0,2,1)$. The plotted analytical rates use the latter. Sample-minimum points at $\eta=.05,.01,.001,10^{-5}$ use $N=19,99,999,99\,999$ independent calibration channels from fixed nested streams. At $10^{-5}$, the measured sample-minimum mean rates are $.19480/.13209$ nat/user/use (moderate/strong), compared with the analytical rates $.11732/.04309$. At $\eta=10^{-6}$ only the analytical rates and required sample count were computed; the $999\,999$-draw calibration was not run. The dotted curve represents the sample-minimum calibration count, not a measured rate. The supplement gives seed rules and complete data.
Across measured targets, the sample-minimum method attains higher rates but needs repeated channel draws. The analytical design requires no calibration draws, and its cost advantage is largest for a small number of covariance types and small $\eta$; it is not automatic when $J=K$. At $\eta=10^{-5}$, 99\,999 channels were sampled for each profile. The Xeon wall-clock times were 721 and 787 s for two concurrent one-BLAS-thread jobs; they are not directly comparable to Table~\ref{tab:runtime}, which used another host. At $10^{-6}$ only the sample count is projected. Importance sampling can lower rare-event simulation costs \cite{benrached}, so the $1/\eta$ count applies to this sample-minimum comparator, not every simulation-based design. In scheduling and admission control, repeated rate decisions can reuse channel draws when score definitions permit. Different prefix orders may require fresh edge evaluations. The analytical method is useful when a fixed joint guarantee and bounded design effort are needed, especially for few covariance types.

\subsection{Runtime, memory and a rare-event diagnostic}\label{sec:runtime}
Table~\ref{tab:runtime} measures the dense moderate model with $K=M$, $\gamma=1$ and $\eta=.05$. Times are medians of five runs on one BLAS thread of an AMD EPYC 9V74 host. Covariance matrices are already available to both methods. Analytical time includes affine statistics and joint-band design, but no DE baseline calculation; sample-calibrated time includes its DE direction, covariance factors and the complete generation/evaluation of $N$ channels. Exact-rational replay is a separate offline verification task and is not included in either dense timing.
\begin{table}[t]\centering\small
\caption{Measured dense design cost (seconds). SC-$N$ uses $N$ calibration channels. RSS is the peak of the complete benchmark process, including Python and both methods, not an algorithm-only memory bound.}\label{tab:runtime}
\begin{tabular}{@{}rrrrr@{}}\toprule
$M=K$&Analytical&SC-19&SC-146&RSS (MiB)\\\midrule
32&0.0022&0.0075&0.0342&139.4\\
64&0.0038&0.0182&0.0879&140.9\\
128&0.0171&0.0956&0.4594&146.0\\
256&0.0894&0.5122&2.7247&164.8\\
512&0.6349&3.4903&17.7385&238.7\\
\bottomrule\end{tabular}\end{table}

For the three-group experiments, the analytical design is faster than the sample-minimum implementation. This advantage depends on statistical states and the target sample count. The distinct-covariance results in Table~\ref{tab:unique} show that at $J=K$ and moderate $\eta$, sample calibration may use less computation. Supplementary timings separate the fixed DE direction, sampling setup, per-channel evaluation and scalar design; streaming calibration does not store all $N$ channels.

At $M=K=128$, moderate correlation and $\eta=10^{-3}$, a 5000-channel test gives zero grouped-edge failures for the analytical rate $.142831$. The individual one-sided 95\% binomial upper limit is $.00059897$. A separately calibrated SC-999 point has mean rate $.220159$ and one failure, with upper limit $.00094842$. This diagnostic has enough resolution to test the $10^{-3}$ scale; a smaller 500-channel test would give only a $.005974$ upper limit. Each interval concerns the fixed design in the stated 5000-trial experiment. SC-999 has the marginal guarantee \cref{eq:scenario_marginal}, not a conditional $10^{-3}$ guarantee for every calibration set.

The evaluation uses 800 rational-model, 2000 spatial-model, 2000 calibration-curve, and 5000 rare-event validation draws in separate protocols (9800 held-out channels in total). All 128 rational certificates and 70 regression checks passed (64 core tests and six extended-study checks). These checks test the numerical implementation; the probability guarantees follow from the theorems.
\section{Discussion and limitations}
The certificate has three sources of conservatism. The affine bound is a lower bound on the mean. It is best only within the stated affine-test class. The spectral chord and Gaussian MGF can make the probability bound conservative. Grouped interference sets can make the rate box smaller than a box based on a true user-by-user SIC chain. A better scalar optimizer cannot remove these other losses. The matched-risk comparison shows this clearly: a small dual gap on one band does not mean that the rates are close to the best physical outage rates. This explains the higher rates obtained by sample calibration in the tested cases.

Theorems~\ref{thm:affine} and~\ref{thm:box} allow covariances that do not commute and may be singular. But the rate guarantee assumes independent proper-complex Gaussian user channels, known fixed covariances, fixed powers, and ideal receive-side CSI. It does not cover CSI errors, multi-cell interference, finite-blocklength codes, or non-Gaussian fading. The affine moment theorem applies to other distributions with the required moments. The Gaussian moment and MGF formulas do not. If covariances are uncertain, a separate valid confidence bound is needed. Simply using an estimated $A_i$ is not enough.

All six group orders are compared in the supplementary experiments. The proposed order $(0,2,1)$ is selected by the stated shifted-log objective in three of four $M\in\{64,128\}$ settings, while a different order leads at strong correlation for $M=64$. Each order is fixed using statistics before a data channel is observed. Mixing boxes from separately optimized risk vectors would require a common event or extra risk accounting. The full-array experiments retain these restrictions. Exact rational verification is feasible for the declared repeated-block models; extending it to dense physical covariance estimates and their confidence regions remains a separate computational task.

\section*{Reproducibility}
The supplementary material provides the experimental specification and software with all 128 rational certificates, spatial and calibration data, same-host distinct-covariance timings, runtime records, and the independent verifier. The manuscript and supplement have standalone LaTeX sources. No private data are needed. The rational verifier and floating-point spatial evaluator are separate entry points; the second never labels its output an exact certificate.

\section*{Declaration of AI Use}
During the preparation of this manuscript, the authors used ChatGPT (OpenAI) to assist with language editing and manuscript organization. The authors reviewed and revised the content as necessary and take full responsibility for the final content of the manuscript. 
\appendices
\section{Gaussian interference moments}\label{app:moments}
Let $x\sim\CN(0,C)$ and $Y=xx^*$. Complex Gaussian integration by parts, equivalently Wick pairing, gives for every deterministic matrix $A$
\begin{align}
 \E(YAY)&=CAC+\tr(CA)C,\label{eq:wicktwo}\\
 \E Y^2&=C^2+cC,\qquad c=\tr C,\nonumber\\
 \E Y^3&=2C^3+2cC^2+(c^2+\tr C^2)C.\label{eq:wickthree}
\end{align}
For $Z=Y-C$ these imply
\begin{equation}\label{eq:centered_moments}
\begin{gathered}
 \E Z=0,\qquad \E Z^2=cC,\\
 \E(ZAZ)=\tr(CA)C,\qquad \E Z^3=C^3+c^2C.
\end{gathered}
\end{equation}
Expand $(Y-C)^3$ and keep each $C$ in its original position. The three terms with two occurrences of $Y$ contribute $3C^3+2cC^2+\tr(C^2)C$, and the remaining deterministic terms contribute $2C^3$. Combining with \cref{eq:wickthree} gives the last identity in \cref{eq:centered_moments}.

For independent columns, $\Delta=\sum_k Z_k$. Terms in $\E\Delta^2$ involving different columns vanish. Terms of $\E\Delta^3$ with a singleton column also vanish, including the nonadjacent pattern $Z_iZ_jZ_i$, since one can condition on all columns except $j$. So
\[
\begin{aligned}
 V&=\sum_k c_kC_k,\\
 D&=\E\Delta(I+Q+\Delta)\Delta\\
 &=V+\sum_k\tr(QC_k)C_k+\sum_k(C_k^3+c_k^2C_k),
\end{aligned}
\]
which proves \cref{eq:Vgauss,eq:Dgauss}. It also gives
\begin{equation}\label{eq:raw_moments}
 \E T^2=B^2+V,\qquad \E T^3=B^3+BV+VB+D.
\end{equation}

For exact repeated covariance blocks $A_k=I_{M/d}\otimes\mathsf A_h$, with $n_h$ prefix columns of type $h$, let $\alpha_h=\tr(\mathsf A_h)/d$ and $Q_b=\sum_h n_h\mathsf A_h/M$. The block formulas are
\begin{align}\label{eq:block_moments}
 V_b&=\sum_h\frac{n_h\alpha_h}{M}\mathsf A_h,\\
 D_b&=\sum_h\left\{
 \frac{n_h}{M}\left[\alpha_h+\frac{\tr(Q_b\mathsf A_h)}d+\alpha_h^2\right]\mathsf A_h
 +\frac{n_h}{M^3}\mathsf A_h^3\right\}.\nonumber
\end{align}
Every mean trace is a block trace divided by $d$. The terms $1/M$ and $1/M^3$ remain physical-dimension factors. These are formulas for deterministic moments of the full random channel.

\end{document}